\documentclass[format=acmsmall, screen=true]{acmart} 

\includecomment{comment}
\specialcomment{notes}{\begingroup\sffamily\color{blue}}{\endgroup}

\usepackage{balance}  
\usepackage{graphics} 
\usepackage[T1]{fontenc}
\usepackage{microtype} 
\usepackage{ccicons}  
\usepackage{verbatim}

\usepackage{microtype}
\usepackage{url}
\makeatletter
\g@addto@macro{\UrlBreaks}{\UrlOrds}
\makeatother

\usepackage{CJKutf8}
\usepackage{caption}
\usepackage{subcaption}
\usepackage{dcolumn}
\usepackage{xspace}
\usepackage{bm}
\usepackage{wrapfig}
\usepackage{dcolumn}

\usepackage{booktabs}
\usepackage[detect-all]{siunitx}

\usepackage{tablefootnote}

\usepackage{tikz}

\usepackage{todonotes}

\def\plaintitle{}

\def\emptyauthor{}
\def\plainkeywords{}

\definecolor{linkColor}{RGB}{6,125,233}
\hypersetup{%
  pdftitle={\plaintitle},
  pdfauthor={\emptyauthor},
  pdfkeywords={\plainkeywords},
  bookmarksnumbered,
  pdfstartview={FitH},
  colorlinks,
  citecolor=black,
  filecolor=black,
  linkcolor=black,
  urlcolor=linkColor,
  breaklinks=true,
}

\newcommand{\ie}{{\emph{i.e.}},\xspace}

\newcommand{\eg}{{\emph{e.g.}},\xspace}

\newcommand{\GH}{{\sc GitHub}\xspace}
\newcommand{\LI}{{\sc LinkedIn}\xspace}

\newcommand{\SO}{StackOverflow\xspace}

\usepackage{color, colortbl}
\definecolor{Gray}{gray}{0.9}

\usepackage{ifthen}
\newboolean{showcomments}
\setboolean{showcomments}{true} 
\ifthenelse{\boolean{showcomments}}
  {\newcommand{\nb}[2]{
    \fcolorbox{gray}{yellow}{\bfseries\sffamily\scriptsize#1}
    {\sf\small$\blacktriangleright$\textit{#2}$\blacktriangleleft$}
   }
   
  }
  {\newcommand{\nb}[2]{}
   
  }

\newcolumntype{L}[1]{>{\raggedright\let\newline\\\arraybackslash\hspace{0pt}}p{#1}}
\newcolumntype{C}[1]{>{\centering\let\newline\\\arraybackslash\hspace{0pt}}p{#1}}
\newcolumntype{R}[1]{>{\raggedleft\let\newline\\\arraybackslash\hspace{0pt}}p{#1}}

\newcounter{RQCounter}
\newcounter{HCounter}
\newcounter{RSCounter}
\newcommand{\RQ}[2]{%
\refstepcounter{RQCounter} \label{#1}
 	\vspace{0.04in}
    \noindent \textbf{RQ\arabic{RQCounter}.~#2
    }
}

\usepackage{framed}

\newcommand{\rr}[1]{\textbf{RQ}{\ref{#1}}}

\usepackage{soul}
\definecolor{almond}{rgb}{0.94, 0.87, 0.8}
\definecolor{antiquewhite}{rgb}{0.98, 0.92, 0.84}
\definecolor{electriclavender}{rgb}{0.96, 0.73, 1.0}
\definecolor{rdd}{rgb}{0.85, 0.8, 0.95} 

\newcommand{\pkg}[1]{\small \texttt{#1}}

\newcommand{\quot}[1]{``\textit{#1}''}
\newcommand{\footnoteurl}[1]{\footnote{\url{#1}}}

\usepackage{pifont}

\makeatletter
\newcommand\footnoteref[1]{\protected@xdef\@thefnmark{\ref{#1}}\@footnotemark}
\makeatother

\usepackage{color, colortbl}
\definecolor{Gray}{gray}{0.9}

\usepackage{framed}
\usepackage{mdframed}
\mdfdefinestyle{MyFrame}{%
    outerlinewidth=0pt,
    innertopmargin=\FrameSep, 
    innerbottommargin=\FrameSep, 
    linewidth=0pt,
    topline=false,
    rightline=false,
    leftline=false,
    innerrightmargin=10pt,
    innerleftmargin=10pt}

\usepackage{quoting}
\quotingsetup{leftmargin=10pt,rightmargin=10pt,vskip=3pt}

\usepackage{enumitem}
\setlist[itemize]{noitemsep}
\setlist[itemize]{nolistsep}

  {\list{}{\leftmargin=#1\rightmargin=#1}\item[]}%
  {\endlist}

\usepackage{amsmath}

\setcopyright{none}

\begin{document}


\title[How Do Issue Reports Generate Demand for Developer Effort in Open Source?]
{How Do Issue Reports Generate Demand for Developer Effort in Open Source?: A Case Study}

\author{Marat Valiev}
\email{marat@cmu.edu}
\orcid{1234-5678-9012}
\author{Bogdan Vasilescu}
\email{vasilescu@cmu.edu}
\author{James Herbsleb}
\email{herbsleb@cmu.edu}
\affiliation{%
  \institution{Carnegie Mellon University}
  \city{Pittsburgh}
  \state{PA}
}

\begin{abstract}

Ensuring that maintainers of Open Source Software are capable of putting enough effort to address all reported issues is an essential condition of project sustainability.
To understand factors generating such demand for maintainers' effort,
we use a combination of interviews with project maintainers and issue reporters, and mining \GH data.
Specifically, we look into how maintainers prioritize their effort and what external factors they consider, in projects facing high demand for maintainers effort.
We further interviewed 64 issue reporters from 12 popular projects, asking them what context their issue originated from and what was their usage status at the time of reporting.
We then developed a set of signals to automatically differentiate between issue sources and evaluated their predictive power using the previous interviews as the ground truth.

We found that projects facing high effort demand tend to be at the very end of the dependency chain, serving either end users or end programmers.
We found that in our sample issues originated dominantly from work-related environment, and were mostly reported by established users, as opposed to new adopters and one time users.
While we found no significant relation between reporter's usage status and the origin context of their issues, we found that established users dominantly report bugs, as opposed to new adopters and one time users, who mostly ask questions.
Finally, we found that while there is no a single decisive signal that can differentiate issue sources, there is a set of medium strength signals that can be used jointly.
We hope that our findings would help inform projects' practices of effort demand prioritization,  improving sustainability in projects with inadequate supply of effort.

\end{abstract}

\maketitle

%
%


%

\begin{comment}
Intro:

\end{comment}

\section{Introduction}

Sustainability of open source infrastructure, on which we heavily rely, is often called into question~\cite{eghbal2016roads}.
To remain relevant, open source infrastructure, like all other software~\cite{lehman1980programs,eick2001does}, needs to be maintained and needs to evolve: to fix bugs, to patch vulnerabilities, to update dependencies, and to adapt to evolving requirements, new use cases, and changing environments. 
However, the supply of developers maintaining open source infrastructure is limited. 
At the same time, broad and often controversial discussions on funding, fairness, corporate involvement, stress, and even burnout have started to emerge~\cite{miller2019people,german2018my,zhou2016inflow}.
Maintainers, volunteers and paid developers alike, report being overwhelmed with the amount of support requests, bug reports, feature suggestions, and patch submissions, all demanding their time and all highly visible.
For example, in a widely read blog post "What it feels like to be an open-source maintainer"\footnote{\url{https://nolanlawson.com/2017/03/05/what-it-feels-like-to-be-an-open-source-maintainer/}},
Lawson describes his struggle with a large amount of incoming requests in the issue system: "There are still more than a hundred waiting in line. 
But by now you’re feeling exhausted; each person has either had a complaint, a question, or a request for enhancement." 
Sustainability requires that demand and supply of maintenance effort are balanced.

On the supply side, the motivation for maintainers to contribute to open source have been well studied~\cite{lakhani2003hackers,von2012carrots,steinmacher2018almost,miller2019people},
surfacing many aspects of OSS contributors, such as motivation and barriers to join projects, factors for sustainable contribution and reasons to leave.
Also the technical and social mechanism of how maintainers interact with other stakeholders have been studied in depth (\eg how pull requests or code reviews are managed and prioritized~\cite{gousios2016work,tsay2014let,german2018my}).

In contrast, in this paper, we explore the external demand for maintenance effort, about which little is known. 
We explore both the what and the who of maintenance demand, that is, what kind of requests are posed to the projects and who poses those requests. 
To that end, we manually code a large sample of 237 
GitHub issues in 14 Python projects  
different across a number of key dimensions.
We additionally survey the creators of the issue to learn about their demographics and their relationship to the project.
Among others, we observe that over a half of issues originated from commercial context, and less than a half of all cases software adoption is public.
In our study, we focus on issue discussions on GitHub and analyze both the content of the issue, characteristics of the user posting it and their interactions. 
We focus on issues because they are the dominant form of communication to request maintenance work in many open source projects. While some support work may be done in other channels (e.g., Slack or StackOverflow, by the maintainers or other community members) most external maintenance requests, including bug reports and feature requests, are communicated through issue trackers.

Understanding the demand for maintenance effort will provide an important grounding for the research community and an important step in understanding and potentially influencing the dynamics in open source toward more sustainable practices in future work. For example, it will provide context for discussions such as:
\begin{itemize}
    \item What are strategies to place more of the maintenance cost on the person creating the work? Examples currently explored by some open source projects include enforcing issue templates \cite{perez2016ten}, requiring community discussions and responses\footnote{
    E.g.\ as done by npm CLI team \url{https://twitter.com/maybekatz/status/953402549293350913}
    },
    or interactive deduplicating of issues \cite{zhang2018within}. Strategies like this could curb demand either by reducing less important requests or by making requests easier to handle.

    \item What are sustainable practices to prioritize maintenance work? For example, one could argue that requests from corporate users should be prioritized or that those requests should not be prioritized unless the corporation supports the project financially. Once we understand both supply and demand better, larger discussions around fairness \cite{german2018my} and free riding \cite{ostrom1990governing} in open source can be revised.

    \item How can we encourage a better balance between maintenance supply and demand in open source projects? 
    One could explore whether detecting and signaling an unbalance between maintenance supply and demand encourages more developers to contribute, for example through ``Project in Need'' badges or other interventions. 
\end{itemize}

Importantly, the who behind an issue is often not very transparent, beyond a link to a more or (often) less descriptive GitHub user account.
In 53\% the use is not publicly visible in the user's profile,
in 72\% the issuer does not share an affiliation in the profile, 
and 70\% of all requests are posted by users with empty \GH profiles, essentially anonymously.
However, for several potential interventions it may be valuable to signal more clearly the issue reporter's affiliation and relationship to the project 
(\eg to prioritize issues by sponsors or non-profits, 
or to take the reporter's experience into account).
To that end, we explore (with the ground truth of our survey) what kind of signals we can automatically infer and amplify from public repository data that may be useful for such considerations, 
such as prevalence of certain types of user activity, or reporter's job profile.

\begin{figure}[t]
    \centering
    \includegraphics[width=0.5\columnwidth]{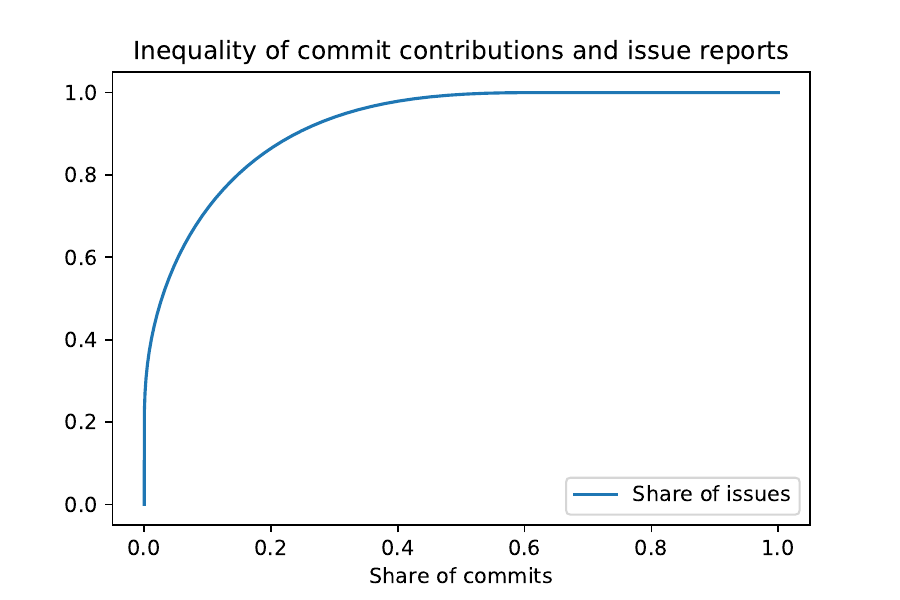}
    \caption{Inequality of issue reporting and code contributions on \GH, 
            over 28 million users who made at least one commit or reported an issue.}
    \label{fig:freeriders}
\end{figure}

Besides transparency issues, there is also a good deal of imbalance in the amount of contributions effort appropriators bring to the project.
On \GH, over 83\% of all reported issues were created by users responsible for less than 17\% of all commits on that platform.
At the same time, 72\% of code contributors (\ie effort producers) did not report a single issue (see Figure \ref{fig:freeriders}).

Historically, maintainers of OSS projects deployed various strategies to prevent effort overappropriation, \eg by accepting only certain types of requests.
\pkg{TensorFlow}, a machine learning framework,
limited issue reporting to only bugs and performance issues, 
leaving out user support requests.%
\footnote{\url{https://github.com/tensorflow/tensorflow/blob/master/ISSUES.md}}
A similar policy was adopted by other projects, \eg \pkg{numpy}\footnoteurl{https://numpy.org/gethelp/} and
\pkg{requests}\footnoteurl{https://requests.readthedocs.io/en/master/community/support/}
diverted users to StackOverflow for general support questions.
While drawing effort appropriation barriers along issue types worked for these packages,
as we show further, it might be suboptimal in other contexts.

Limiting effort demand by only certain type of requests is not the only strategy used by maintainers.
Some projects that are often offered as a part of Infrastructure-as-a-Service (IaaS) model, used special licenses to impose barriers on certain types of users, 
rather than using effort demand type.
In classic software projects, like \pkg{tensorflow}, those who reap the benefits are the same who consume effort, \ie software users.
In IaaS world, however, it's infrastructure providers who reap the benefits in the form of revenue, 
while users request effort directly from project maintainers.
This situation does not allow project maintainers to effectively negotiate for resource contributions or set barriers.
Quoting Eliot Horowitz, a co-founder of \pkg{MongoDB} project, 
\quot{Unfortunately, once an open-source project becomes interesting, 
it is too easy for cloud vendors who have not developed the software
to capture all of the value while contributing little back to the community.}
In October 2018, \pkg{MongoDB} prominently introduced changes to the project's license, imposing additional constraints on commercial users, targeting cloud providers in particular.%
\footnoteurl{https://hub.packtpub.com/mongodb-switches-to-server-side-public-license-sspl-to-prevent-cloud-providers-from-exploiting-its-open-source-code/}
A similar license change was implemented by another open-source 
project, \pkg{Redis}, in February 2019.%
\footnoteurl{https://redislabs.com/blog/redis-labs-modules-license-changes/}
Other high profile projects, such as \pkg{ElasticSearch}, \pkg{Confluent}, \pkg{CocroachDB}, \pkg{Timescale}, etc., followed their example since then.
It is not clear, however, in what context and for what projects this model could work.

Looking beyond these examples, can we generalize strategies to make a playbook for project maintainers to reduce effort demand, cost, and, perhaps, get better at converting the demand to supply?
The above can serve as anecdotal examples of strategies applied in different circumstances.
Different project context might call for different strategies to maintain effort balance.
Even in the cases above, effectiveness of these measures was called into question as Amazon, one of the biggest cloud providers, 
simply started its own fork of \pkg{ElasticSearch} only few months after its license change\footnoteurl{https://aws.amazon.com/blogs/opensource/keeping-open-source-open-open-distro-for-elasticsearch/}.
Perhaps, it would be better to have signals of mismatch between effort supply and demand and sources of effort requests to inform development of effort management strategies to fit project context.

To this end, we report on a mixed-methods case study of 26 
open-source projects part of the PyPI Python ecosystem, combining
data mined from the projects' \GH repositories and interviews of
project maintainers and issue reporters.
We study who the effort appropriators are and we investigate 
potential signals that can be used to distinguish between types 
of appropriators and their project adoption status --- two types
of information that could be useful to maintainers when deciding
how to prioritize requests.
Specifically, we develop and evaluate a set of signals to identify 
the context in which reported issues were discovered, including 
commercial, personal, and academic usage, and new versus long-time 
users.
We also look into how such context was used by maintainers to 
prioritize how they spend their effort, if at all. 
Among our findings, we highlight that existing practices used by 
maintainers to prioritize effort demand make only limited use of 
such differentiation.
We find that there are likely no strong signals that can be used to
identify issue context, but there are many either weak or sparse signals
that can be used jointly.
Our findings can be used to inform project decisions for 
better sustainability in a situation of scarce resources.

\section{Related work}

Our study builds on a substantial body of literature on supply of and
demand for contributor effort in open source.
In this section we review research on the factors that attract effort 
to open source projects, factors that create demand for effort, and 
evidence for the prevalence of mismatches between supply and demand.

\subsection{Developer Participation: Supply of Effort}

Previously, a ``private-collective'' model of innovation was proposed%
~\cite{hippel2003open} to explain individual participation in terms 
of the private returns individuals receive, including solving their 
own problems and contributing the solution to the community for use. 
Later, the definition of what private problems developers try to solve 
has been substantially expanded to include objectives such as learning 
or even building reputation to signal their skills to potential 
employers. 
Intrinsic developer motivation was also expanded with the value of 
enjoyment and gift culture benefits~\cite{bitzer2007intrinsic}. 
It was shown that technical changes that reduce the costs of participation 
result in an enlarged pool of contributors~\cite{islam2017but}. 
The private-collective model also helps to anticipate how developers 
respond to the possibility of monetary rewards. 
If their private motivation is intrinsic or extrinsic, they are more 
amenable to monetary rewards, and less so for community motivation%
~\cite{krishnamurthy2014acceptance}. 
Adherence to open source ideology also impacts effectiveness, 
attracting more participants, but slowing task completion%
~\cite{stewart2006impact}. 

The body of research on motivating volunteers or companies to invest 
effort in OSS suggests that the factors that drive contribution 
are not related in any obvious way to how widely used a project
is or how much need for maintenance it has.
Factors that were found to influence where volunteers spend their effort~\cite{roberts2006understanding, lakhani2003hackers, marlow2013activity}
include using new and exciting technologies, providing opportunities to 
learn and creating a portfolio of work to impress prospective employers. 
Companies support projects when they align with the interests of their 
business~\cite{west2006challenges, andersen2012commercial, gonzalez2013trends, 
schaarschmidt2015firms}, \eg adding features to an open-source project 
that will increase the sales of their complementary proprietary product. 
These factors do not necessarily influence volunteers or companies to 
focus their contributions on projects that need their effort the most.

While we do not (and can not) directly measure all types of motivation 
to provide effort revealed by the literature, the design of the measures 
we collect attempts to approximate most of these dimensions through 
the identification of academic/commercial/hobby/community background 
of issue reporters and hypothesising (and observing) their likely 
behaviors.

\subsection{Demand for Development Effort}

Software maintenance is modifying software ``to correct faults, 
improve performance or other attributes, or adapt to a changed 
environment.''~\cite{IEEE1993}.
Open source software, like any software, requires maintenance and new 
features to remain relevant. 
This creates demand for developer effort, with severe consequences:
unfilled demand would render projects obsolete until the necessary 
improvements are made.
The questions of demand for tasks such as issue fixes/new features, 
coordination, mentorship, bug triage, testing, and documentation 
have been investigated indirectly. 
For example, it was documented how the core team in Apache explicitly 
prioritizes bug fixes by the size of user population and how that, 
in turn, increases the resolution times for issues affecting few 
users~\cite{mockus2003understanding}.
It was noted~\cite{grand2004resource} that new core team members 
typically join when they bring expertise that is currently lacking, 
\ie fulfilling missing demand. 
The projects in an ecosystem typically need coordinators~\cite{poo2016release} 
who ensure that the individual projects have features needed for an 
ecosystem-wide release. 
Work on managing open-source requirements~\cite{xiao2018computing,
scacchi2002open} shows how demand is discovered, analyzed, prioritized, 
and validated within discussions and issue requests. 
%
%
Popular projects need help triaging user-reported issues~\cite{anvik2006should} 
and triagers save tremendous amount of developer effort~\cite{xie2013impact}. 
The lack of developers with extensive expertise was associated with 
lower productivity and quality in recently offshored projects%
~\cite{mockus2009succession,mockus2010organizational}. 
Many ways to predict demand have been investigated. 
For example, historic relationships among changes in a system were 
used to predict where future changes (demand) will occur%
~\cite{hassan2004predicting}.
Other examples include research on how demand may be inferred from 
the extent of changes in upstream or interdependent (when a combination 
of projects makes a meaningful downstream product) projects%
~\cite{poo2016release,bogart2016break}. 

It is also the case that not all usage of open-source (and, thus, 
demand for maintenance effort) is observable on social coding platforms.
Kalliamvakou et al \cite{kalliamvakou2015open} conducted a survey 
and a series of interviews to explore development practices on \GH.
Out of 240 survey participants, only 67 (28\%) indicated they adopted 
\GH to contribute to open-source.
Further interviews with 30 users randomly selected from those 
indicated they participate in collaborative projects, with 24 (80\%) 
reporting they are using \GH primarily for job-related purposes. 
This estimate can be used to calibrate our measures of private 
contributions (that count only contributions to private \GH projects). 

In this paper we primarily focus on the demand generated by direct 
and indirect users and by classifying these users into community, 
commercial, academic, and hobby users.

\subsection{Match and Mismatch Between Effort Supply and Demand}

Participants in open source ecosystems, both volunteers and firms, 
are generally free to make contributions wherever they want. 
These individual decisions bring about an emergent allocation of 
effort across the projects in an ecosystem. 
Other than the actions of individual participants, there is generally 
no mechanism to force, or even to nudge, participants to apply effort 
where there is the greatest need. 
This is one major difference between peer production communities and 
commercial firms participating in markets, where the forces of supply 
and demand determine price, a very strong signal guiding the allocation 
of resources~\cite{dalle2003allocation}. 

There are many examples of mismatch between effort supply and demand
in related domains outside of open-source.
A study of another peer production community, Wikipedia, examined 
the alignment of article quality with popularity, and found strong 
evidence of mismatch, meaning, for example, that two billion page 
views per month were for articles in high demand but with relatively 
low quality, while there are a large number of very high quality 
articles that are rarely accessed~\cite{warncke2015misalignment}. 
There is also evidence from the way nonprofits allocate volunteer 
time that it is unrelated to objectively measured community needs, 
but based rather on volunteer preferences and members' and leaders' 
perceptions of the severity of problems~\cite{markham1999nonprofit}. 

The study of requirements management points out the difficulties of 
discovering, articulating, and implementing features 
even when the development effort is plentiful%
~\cite{xiao2018computing}.
The lack of development effort has been documented in the highly 
publicised in the Heartbleed bug~\cite{durumeric2014matter}, but we are 
not aware of a systematic investigation of cases, causes, or 
consequences of such undersupply or how to recognize and address it. 
Regarding the question of supply and demand we conducted a survey 
to better understand how maintainers prioritize which issues they
will address.

Closer to our study, there have been a few investigations of how 
issue reports are generated in open-source.
In a study of the connection between usage of issue trackers by 
open-source projects and project success it was found that 33\% 
of developers reported issues in their projects, and 42\% of users 
did not contribute to the code base~\cite{bissyande2013got}. 
More recently, a study of patterns of pull requests and issues in 
the NPM ecosystem found that ``Users contribute and demand effort 
primarily from packages that they depend on directly with only a 
tiny fraction of contributions and demand going to transitive 
dependencies''~\cite{dey2019patterns}. 
We also find relatively few issue reports that involve transitive 
dependencies in our sample.
Another study~\cite{ko2010power} of power users in the Mozilla issue 
tracker revealed that most of 150K users in the study reported issues 
not resulting in code change that devolved into technical support, 
duplicates, or narrow feature requests.
Reports that did lead to a code changes were reported by a comparably 
small group of experienced, frequent reporters. 
Analysis of Windows Vista and 7 issue trackers found that bugs 
reported by people with better reputation or located on the same team 
are more likely to be fixed~\cite{guo2010characterizing}; the same 
study also reported that most critical bugs are fixed anyway.
In our sample we identify ``established users'' and find that only 
a small fraction of issue reporters in our sample qualify as 
established users, as also reported elsewhere~\cite{ko2010power}.

To the best of our knowledge, the question of classifying and quantification of sources of effort demand (\ie reported issues) remains relatively unexplored.
Understanding sources of effort demand and their relative size could help to inform resource decisions in OSS projects and help improving their sustainability.

\section{Research questions}

As discussed above, in OSS projects, a necessary 
condition of long term project sustainability is ability to match the 
support requests, bugs, and new features (\ie the effort demand) with 
appropriate contributions (\ie the effort supply).
In case there is not enough supply of effort, maintainers risk to burn 
out and projects risk their sustainability~\cite{miller2019people}.
Possible strategies of resolving this include prioritization of demand
and attracting new resources.
Such prioritization and request for resources require additional 
information on where the demand originates, \eg who benefits the most 
from the project and who possesses the necessary resources.

To select the best effort management strategy we need to understand the factors that projects might want to take into account, \ie the problem space, first.
We might expect that the structure of effort demand in a feature complete projects~\cite{coelho2017modern} is quite different from projects that did not release their first stable version yet.
Projects providing low-level API probably will have quite different audience, and, consequently, different requests for effort, than projects intended for end users.
The full range of signals to be used for better effort management strategy selection, 
however, is unclear and requires further research.

The first step to developing sustainable effort management practices is to understand what factors should be taken into account by project maintainers.
We could see how maintainers limited effort appropriation by restricting certain type of  effort appropriation (\eg support questions) or deployed license restrictions on certain types of users, depending on the project context.
However, this evidence is mostly anecdotal and might not reflect the full range of possible project contexts.
To better understand the problem space, \ie factors affecting the choice of management strategies, we need to to look beyond these examples.
Systematization of maintainer goals, strategies they use, and factors leading to the selection of these strategies, might help other maintainers to select the best fit strategy and inform future models to develop better strategies.
Thus,

\RQ{factors}{What are the effort management strategies currently used by maintainers in OSS projects, and how they relate to the project context?}

Whether on the project or per-request level, maintainers need to know where the demand comes from to develop effective effort management strategies.
While the full answer might be a bit more complicated, as the first approximation we can characterize appropriators by how much resources they can potentially contribute to the project.
We could see already how in the MongoDB case, the deployed license policy targeted a specific set of users in their consumption chain, IaaS vendors.
Notably, this change did not affect other users, even customers of those IaaS vendors actually using these products.
While MongoDB and Redis still get some resources from smaller appropriators in form of direct code contributions and paid support, IaaS vendors, such as Amazon, have a lot more resources, and thus can potentially contribute more. 
So, the first dimension along which we can differentiate effort demand is the amount of resources at appropriators' disposal.

A mere access to resources, however, does not fully characterize effort demand.
Description of demand sources is a bit more nuanced than simply understanding how much resources are at appropriator's disposal, \eg by deriving their commercial affiliation as it was done in effort supply studies\cite{riehle2014paid,claes2018towards}.
For effective negotiation, maintainers seeking to attract resources to their project  also need to know the appropriator's degree of engagement, 
\ie how costly it would be for the requester if their effort demand request is not satisfied.
For example, a problem in Cobol, a legacy programming language still used in many financial systems, might be a lot more critical to users of such systems, comparing to a problem discovered in a new tool not so deeply entrenched in their infrastructure; in this case, maintainers of Cobol-related projects have better leverage on effort appropriators.
Besides simple negotiation for resources, established users might be more familiar with software internals, making them more suitable for potential recruitment as project contributors.
We might expect other differences in effort appropriation patterns between users and non-users, such as higher share of support questions from newcomers and more bugs reported by advanced users.
Thus, we can expect the degree of engagement to be another important characteristic of effort demand.

Yet this is not the full range of factors effort demand can be characterized along,
at the very least we can expect it to have multiple components.
With this in mind, we need to explore,

\RQ{sources}{What are the sources of effort demand in OSS projects?}

Whether on the project or request level, in order for participants in OSS, 
be they volunteers, corporations, foundations, funding agencies, philanthropists, 
or crowdfunders, to take action towards aligning the provision of the 
resource --- maintenance effort --- with its appropriation, they 
require accurate, timely, and actionable information about status 
of supply and demand of effort.
Yet, despite the high level of transparency on social coding platforms
like \GH~\cite{dabbish2012social} and the multitude of \textit{signals} 
available as indicators of developer expertise and commitment%
~\cite{dabbish2012social, marlow2013impression, tsay2014influence}, 
project attractiveness~\cite{borges2018s, fronchetti2019attracts, qiu2019signals}, 
and software quality~\cite{trockman2018adding, prana2019categorizing},
there are still basic questions about the patterns of effort demand
that remain hard to address.

To develop general understanding of effort demand sources, both for research and practical purposes, we need to be able to differentiate them at scale, using available signals.
Besides simply listing potential signals, it's important to know their predictive power and practical usefulness.
On the effort supply side, multiple strategies were previously used to identify commercial contributors, including daytime contribution patterns\cite{claes2018programmers} and email addresses\cite{riehle2014paid, claes2018towards}.
However, many of these signals are sparse or not available in effort demand.
While git commits are usually stamped with the author's email address, reported issues are not.
Often reporter profiles don't contain enough data to derive their daily activity patterns.
So, even a strong signal might have limited practical application for practical purposes due to its sparsity.

Another issue with available signals is their interpretation.
Signals might be non-linear (\eg number of days since reporter's first issue), 
categorical (\eg reporter affiliation with the project on \GH), 
or even open text (\eg reporter's bio).
Some signals are multidimensional in nature, \eg contribution patterns in work-time vs.\ off-time.
Interpretation of these signals might be more complicated than running a large array of data through a regression, and requires qualitative investigation.
Thus,

\RQ{signals}{What signals can be used to differentiate effort demand by sources?}

\section{Methodology}
\label{sect:methodology}

To explore existing effort management practices and their interaction with project context, we interviewed maintainers of 14 OSS Python projects hosted on \GH.
We then conducted another series of interviews with issue reporters (\ie effort appropriators) in another 13 projects, to determine the source of these issues.
The demographics of both groups of projects can be found in Table \ref{tab:proj_list}.
Finally, using data obtained from the interviews as the ground truth, 
we collected a range of signals from issues and reporter profiles,
and evaluated their predictive power to differentiate sources of effort demand.

In this study, we used two groups of projects, sampled from Python Package Index (PyPI), the official repository of Python packages.
Python ecosystem was chosen due to a combination of language diversity and popularity.
It is the second most popular programming language on \GH\footnoteurl{https://octoverse.github.com/}.
However, unlike JavaScript, the most popular language on \GH, which is heavily skewed to web development, Python projects belong to many different domains, including desktop software, Machine Learning applicationd, security, etc.
Such diversity is especially important to get a broader view on existing practices, which might be domain-specific.

The first group of 35 projects was made of packages hosted on \GH,
having at least 200 reported issues in the year of 2019,
all while having at most five contributors in the same time period.%
\footnote{list of packages, along with their repositories obtained from \url{https://libraries.io/data}. 
Issue and contribution statistics were retrieved using \GH API.
}
It is expected that a limited supply of effort in these projects, combined with high demand,
is more likely to force maintainers to develop effort management practices and make them more aware of the factors taken into account in development of such practices.
Thus, this group of projects is important to understand the relation between effort supply and project context factors.

Even in this study, we observed several projects using bots to automatically close unattended issues,
which potentially means the number of closed issues becomes less reflective of project team's productivity.
While duplicated and invalid issues that were closed without much effort before, 
it was relatively easy to discard these issues from analysis using issue status or labels.
Bots, however, close unattended issues without assigning labels or correct status,
and occasionally can close ``normal'' issues waiting for an action from either maintainers or the reporter.
Introduction of such a bot in standard \GH actions\footnote{\url{https://github.com/actions/stale}} in August 2019 will likely result in wider adoption of this practice on \GH and might undermine validity of previously developed sustainability models.

The second group of 13 projects was selected at random using stratified sampling, controlling for the number of package users%
\footnote{usage information was obtained by counting unique developers authoring commits including package import statements, extracted from World of Code dataset\cite{ma2019world}}.
These projects were used to complement the first group, which, 
while representing the target audience of effort management studies, 
makes a relatively small part of the whole ecosystem and could miss some important cases.
In addition, besides understanding how to deal with high effort demand, 
we might want to look into the circumstances preceding it, to understand 
the degree of leverage and feasibility of early interventions.
So, we might get extra insight into the evolution of effort demand patterns by comparing high demand projects to ``regular'' ones.

Besides simple comparison of effort demand patterns in packages of different popularity,
we might use this to further diversify our sample to get insight into factors that might lead to different effort demand patterns.
Since most published packages have only few users 
(over 90\% of all packages on PyPI have less than 100 users, including their developers),
simple random sampling would result in mostly trivial projects.
At the same time, sampling only popular packages would also result in a biased sample.
For example, we might expect end user projects, such as desktop programs, to have relatively ``few'' users, as their usage will not generate import statements in software code.
Likely, projects in the early stage of their lifecycle might not have enough users - just yet - while understanding their patterns of effort demand might be important for early stage interventions.
Finally, we observed a class of infrastructural projects, placed so high in the dependency chain only few people use them directly.
For example, Python package \pkg{warehouse}, implementing the backend of Python Package Index, is almost never used directly, even though the whole Python ecosystem depends on it.
Thus, this sample of randomly selected projects is instrumental to cover a wider variety of environmental factors that might affect effort demand patterns.
Sampling stratification by usage allows to get a better spectrum of project types and their roles in the dependency chain.

A side observation from this study is that effort demand is not limited only to reported issues, and at least some parts of it are not reflected on \GH.
Even before, some projects on \GH used external issue trackers (\eg \pkg{django}), and others handled version control outside of \GH, using it only as a code mirror  (as, \eg Linux kernel).
What is new in this observation, is that even projects using \GH as the primary code hosting and issue tracker might have substantial amounts of ongoing activity untraceable on \GH.
As one of the maintainers stated, 
\quot{I've just done an hour of project work and none of it was coding or in GitHub issues. As I mentioned, any analysis that focuses on GitHub metrics alone will miss a great deal of important work that happens outside GitHub (grant writing, outreach, conferences, sprint planning, GSoC/GSoD administration and review, "helpdesk" support...)}.
These invisible activities (coordination, fundraising etc.) are more common in most popular projects, while almost non-existent in smaller ones.
Besides the mere fact of activities key to project sustainability being unobservable,
it might impose an extra challenge on project sampling in OSS sustainability research,
as practices used in most important projects are different from general population.

\subsection{\rr{factors}: existing management practices and their relation to project context}

We solicited email interviews from most active contributors in the first group of projects,
to understand their effort prioritization practices and context factors contributing in their choice.
Interviews consisted of two open-ended questions, followed up by clarification questions when necessary:

\begin{itemize}
    \item Would you describe the project as challenged or sustainable, and why?
    \item As a project maintainer, how do you decide what issue to work on?
\end{itemize}

The first question (sustainability status and factors) is intended as a prompt to understand factors of project context affecting project sustainability, also triangulating on sustainability framing as the balance of effort supply and demand.
The question was intentionally broadly worded to avoid framing sustainability in any particular terms.

The second question is intended to understand practices of effort demand prioritization.
Looking at these practices can be especially useful to understand the key dimensions along which effort demand can be characterized.

We received 14 responses total.
In some cases, respondents did not answer the follow up questions so the details level of these responses varied from a couple paragraphs to a full scale interview.
These answers were coded using grounded theory approach and, whenever possible, related to known project characteristics, such as project type, place in the dependency chain, etc.
Overall, we came up with twenty codes grouped into five categories for project context factors and ten codes grouped into five categories for effort management strategies.

\subsection{\rr{sources}: sources of effort demand in OSS projects}
Similar to \rr{factors}, we solicited email interviews from issue reporters.
We sampled up to 30 issues reported by non-contributors from each project, limiting to one issue per unique reporter.
The sampling was limited to issues reported at most three years ago, since origin context of older issues is harder to reconstruct for reporters.
We obtained 182 issues from randomly selected projects first, as those were expected to be more representative for the demand part of effort balancing.
After that, we continued to sample issues from high effort demand projects until reaching saturation with two processed projects, sampling 242 issues total.
Issue reporters were requested to give an online interview with two questions, followed up when necessary:
\begin{itemize}
    \item In what context did you discover this issue?
    \item When, (and whether) you adopted this library?
\end{itemize}

The first question (the context of discovery) is open ended, prompting respondents to describe the source of the issue.
From the negotiations standpoint, maintainers might be interested to understand issue sources to determine how much resources are at the reporter's disposal.
However, reporters might not be interested to disclose, so this question was intentionally put in broader terms.
The goal of such this intentional ambiguity was to understand supplemental factors to issue demand generation, such as role of project's place in the dependency chain, user experience, etc.

The second question (usage status) aims to find out the degree of reporters' dependency on the project.
This information can be used by maintainers to understand leverage over issue reporter to negotiate resource contribution to the project on per-request level.
On the project level, aggregated information about usage status can also be used to understand project's lifecycle stage.
While this question could be derived from the issue context description, pilot interviews showed respondents often omit this aspect, so it was added as an explicit question.

We were able to identify emails of 185 reporters out of 242, asking them for an email interview.
Out of remaining 57 reporters, 36 were requested to answer the same questions via an online form, also prompting to leave an email address for follow-up questions.
Due to low response rate (only five valid responses)%
, after several privacy complaints we stopped soliciting answers from these users.
Overall, we received 64 responses of different detail level in total from 221 reporters, 
49 from randomly sampled projects and 15 from projects with high effort demand.
The responses were coded using grounded theory approach, and related to project characteristics and visible characteristics of effort demand, \eg such as issue type.
Overall, we came up with 16 codes grouped into four categories for issue origin context and eight codes grouped into four categories for reporter's usage status.
%

\subsection{\rr{signals}: signals to differentiate effort demand by sources}

We collected a range of observable signals from issue reports and reporter profiles and analyzed their power to predict the issues origin context and reporter's usage status, using coded responses from issue reporters as the ground truth.
The signals' power is measured using Cohen's D\cite{cohen1992power}.
Intuitively, this metric shows how much difference between groups compares to natural deviation within groups.
D values of 0.2 indicate small effect size, 0.5 - medium, 0.8 - large.
We used the following signals:

\textbf{Weekly activity patterns} were previously used to identify commercial contributors\cite{riehle2014paid,claes2018programmers}.
The idea is that paid programmers tend to work almost exclusively 9AM to 5PM, Monday through Friday.
We cannot state the same about non-commercial activity, which can be done at any time.
Thus, we can assume activity outside of working hours and on weekend to be non-commercial; however, work time activity can originate from either commercial or non-commercial environment.
In practice, only weekdays are easily observable on \GH since often reporter's timezone is unknown.
Timezone information on \GH is only available in commit metadata, which either requires extra analysis, or not available at all for users without public commit activity.

In this study, we test two assumptions. 
First, issues reported on weekends are assumed to be non-commercial.
We use a binary variable, indicating whether the issue was reported on a Saturday or Sunday.
The second assumption is that people with higher share of weekday activity are more likely to be commercial developers.
We use ratio of the number of weekday contributions in the year preceding the issue report to the number of weekend contributions as a signal.

\textbf{Level of private activity} might be used to detect ``commercial'' users.
Until January 2019, private repositories were only available on paid and educational plans.
Even after \GH enabled private repositories on their free plan, 
newly repositories are created public by default.
Since commercial code is usually kept in private, and OSS projects are public by their nature, we might expect users with predominantly commercial activity to have higher amount of contributions in private repositories.
On \GH, we can collect this information from user's timeline, 
which includes the number of private contributions by default.

We used the ratio of contributions in private repositories in the year preceding issue reporting to the number of public contributions.
This signal is expected to generate false negatives more often than false positives, commercial development can happen outside of \GH.
Another reason for false positives is that the display of private activity can be turned off in user profile (on by default),
rendering users even with heavy activity in private repositories as completely public.

\begin{figure}
    \centering
    \includegraphics[width=\columnwidth]{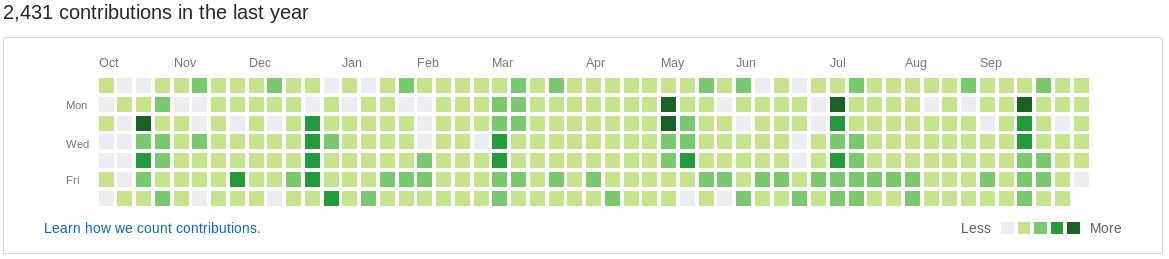}
    \caption{Example of a \GH user activity timeline}
    \label{fig:timeline}
\end{figure}

\textbf{Ratio of code contributions}, similar to activity in private repositories, might be used to detect ``commercial'' users.
Following the same logic, code contributions (\ie effort supply) in ``commercial'' repositories are likely to remain unobserved.
Issue reports in related OSS dependency projects, however, will be observable.
Thus, we might expect lower share of code contributions in ``commercial'' users' activity, comparing to non-commercial ones.

We used share of commits in user's activity in the year preceding the issue reporting as a signal.
This data was obtained from \GH timeline and already accounts for non-public contributions.

\textbf{Job profile match} can be used as a defensive criteria of whether this effort demand does not come from a job-related environment.
Intuitively, issue reported by a user working in a completely different domain is unlikely to be work-related.
The reverse, however, might not be true, \eg users can have personal projects in a job-related domain.
Also, we need to be careful interpreting this signal as not all job profiles are commercial, \eg there are users working for non-profit organizations, OSS foundations etc.

We defined job profile match as ``a person can plausibly use the focal project for job-related purposes in any of the occupied positions they were working at the time of report''.
These matches were manually coded by a hired Software Engineering professional, who was given pairs of \GH issue reports and reporters' \LI profiles.
Such encoding is inherently subjective, but also reflects the expected quality of matching that can be done by project maintainers in practice.

\LI profiles for this signal were mined using Google search for a combination of the reporter's name, \GH username, company name and location.
Only definitive matches were considered, \eg when \LI profile was linked to to the \GH profile, or both profiles had matching profile picture, etc.
Weakening this condition could yield more profiles, 
but would inevitably result in false profile matches.

\textbf{Public usage}, \ie explicit use of a library in reporter's code, might be used to determine the degree of engagement with the project.
Intuitively, a user introducing the same library in multiple repositories over the last few years is likely familiar with the library and has some degree of dependency on it.
Not publicly using the library, however, does not indicate non-usage, since it can happen in private repositories or outside of \GH.

We use presence of a corresponding import statement in any of the reporter's repositories as a signal.
To differentiate recent adopters from established users, we only considered import statements introduced at least a month prior to the issue reporting.
We also did not consider import statements in forked repositories without any commits commits from the issue reporter, as they might not serve as a reliable evidence of personal familiarity with the library.

This signal is not easily observable per say, as some users have hundreds of repositories with sometimes thousands of commits.
However, extraction of this signal can be automated with tools.
For the purpose of this study, we created such a tool and shared it as a part of the replication package.

\section{Results}
\label{sect:results}

The list of projects used in this study, alongside with their demographics, can be found in Table \ref{tab:proj_list}.

\begin{table*}
  \small
  \caption{List of projects used for issue sampling}
  \label{tab:proj_list}
  \begin{tabular}{p{1cm}p{1.2cm}p{0.8cm}p{1cm}p{3.5cm}p{2.3cm}p{3cm}}
    \toprule
    Project
    & Size, commits
    & Age, years 
    & Public users
    & Scope description 
    & Maintained by
    & Audience
    \\
    \midrule
    \multicolumn{7}{c}{Projects facing high effort demand} \\
    \midrule
    P1 
    & 1200  
    & 1     
    & 700  
    & REST API framework
    & volunteer
    & end programmers  
    \\
    P2 
    & 4K  
    & 2  
    & 1K  
    & GUI framework
    & volunteer
    & end programmers  
    \\
    P3 
    & 500  
    & 3  
    & 1500  
    & ML library
    & company
    & end programmers  
    \\
    P4 
    & 300  
    & 3  
    & 700  
    & data processing library
    & company
    & end programmers  
    \\
    P5 
    & 600  
    & 4  
    & NA  
    & CLI content scraper
    & 1.5 volunteers
    & end users
    \\
    P6 
    & 800  
    & 3  
    & 200  
    & content scraping library
    & volunteer  
    & end programmers
    \\
    P7 
    & 18K  
    & 8  
    & 16K  
    & plotting library
    & community
    & end programmers  
    \\
    P8 
    & 1.5K  
    & 6  
    & NA  
    & CLI VCS tool
    & volunteer
    & end users
    \\
    P9 
    & 2K  
    & 5  
    & NA 
    & scalability tool
    & company
    & end programmers  
    \\
    P10 
    & 2K  
    & 5  
    & 16K  
    & chat bot API abstraction
    & community
    & end programmers
    \\
    P11 
    & 400  
    & 2  
    & NA 
    & CLI content scraper
    & volunteer
    & end users
    \\
    P12 
    & 5K  
    & 15  
    & NA  
    & CLI network utility
    & community
    & end users  
    \\
    P13 
    & 7K  
    & 11  
    & 11K  
    & ML toolkit
    & scholar
    & end programmers  
    \\
    P14 
    & 1K  
    & 7   
    & 800  
    & image reader binding
    & community
    & programmers
    \\
    \midrule
    \multicolumn{7}{c}{Projects sampled at random, weighted by usage} \\
    \midrule
    P15 
    & 70  
    & 1     
    & 20  
    & hardware interface
    & company
    & hobbyists
    \\
    P16 
    & 60  
    & 3     
    & 2K  
    & monitoring tool binding
    & volunteer
    & end programmers
    \\
    P17  
    & 18K  
    & 3     
    & 15K  
    & A compiler tool
    & community
    & programmers
    \\
    P18   
    & 29K  
    & 4     
    & 17K  
    & scientific computations \hspace{0.2in}library
    & (mostly academic) community 
    & research programmers
    \\
    P19  
    & 300  
    & 3     
    & 9K  
    & graphics library binding
    & company  
    & programmers
    \\
    P20 
    & 40  
    & 6     
    & 4K  
    & filesystem helper class
    & volunteer  
    & programmers
    \\
    P21 
    & 30  
    & 1     
    & 350  
    & parallel execution primitive
    & volunteer
    & programmers
    \\  
    P22 
    & 500  
    & 5     
    & 45K  
    & Web framework
    & company
    & end programmers  
    \\
    P23 
    & 200  
    & 7     
    & 24K  
    & text processing library
    & volunteer
    & programmers 
    \\
    P24 
    & 70  
    & 2     
    & 1500  
    & network analysis library
    & company 
    & end programmers 
    \\
    P25  
    & 8K  
    & 5     
    & 3K  
    & distributed processing framework
    & company  
    & programmers 
    \\ 
    P26 
    & 10K  
    & 5     
    & 400K  
    & image processing library
    & community
    & programmers
    \\  
  \bottomrule
\end{tabular}
\end{table*}

\subsection{\rr{factors}, effort management practices and their relation to project context}


We found that interpretation of project context factors was fairly similar across all projects.
Factors that brought more resources to the project, such as external contributors, 
bigger core team, or financial support from a company, 
were considered positive,
while factors limiting effort supply or increasing effort demand, such as limiting project team to a single person or heightened user support workload, were considered negative.

Likely, effort prioritization strategies appear to fairly consistent across all projects, 
and being relatively uninfluenced by project context. 
For example, all maintainers tend to prioritize requests with high impact on users, \eg security vulnerabilities, prioritize bugs over feature requests over questions, 
and give higher priority to internal issues in company-maintained projects.

\vspace{1em}
\subsubsection{Project context factors}~

Sustainability factors named by project maintainers can be split into two groups, factors affecting effort supply and factors affecting effort demand.
On the supply side, we have company support, size of the core team and external contributions.
On the demand side, we have project state and the amount of support requests.

\textbf{Company support} was stated as a major project sustainability factor by multiple maintainers, sometimes (project P4) even as the only one.
Multiple projects in our sample were actually controlled by companies (P3, P4, P9 - see Table \ref{tab:proj_list}).
In P1 and P7, maintainers were allowed to spend some of the company paid time on OSS projects.
In P11, an external company provided a project with a small grant to pay external contributors.

In the cases above, the involvement of commercial companies played mostly positive role.
However, in other cases, it had somewhat adverse effects.
Maintainer of P9 reported that company control over project imposed a substantial overhead on project development.
Contributions, both internal and external, had to be accepted by designated officials, which were often inaccessible.
In addition to that, some potential users were wary of the project ownership by a company due to potential vendor lock.
In P12, multiple contributors were paid by employers to implement new features, 
but then were immediately moved to higher priority tasks, leaving no time to make these features public.

Company involvement was observed to have both positive and negative effects.
Companies provide resources, but also tie these resources to internal processes and business interests.
Many projects would not even be possible without supporting companies.
However, in extreme cases the overhead imposed by company processes and excessive prioritization of internal work items might outweigh the benefits.

\textbf{Size and involvement of the core team} was, perhaps, the second influential factor of project sustainability. 
%
In this study, we observed that in many, even large and company-supported projects, the majority of code contributions were made by a single person.
Some of maintainers in these projects explicitly recognized this as a threat to project sustainability (P2, P6), while others (P11) stated their project is sustainable.
In both cases, however, maintainers stated one or the other by comparing their available capacity against the amount of requests they are dealing with.
Maintainers of P2 and P6 faced a decline in their availability (\eg due to a recent job transition in P6), while P11 had the reverse situation (recently got supported by an external company).

\textbf{External contributions} were referred several times in a positive key as a sustainability factor (P3, P5, P11).
The effect of external contributions (\ie coming from outside of core team) was described as lowering the bus factor (P5), and was simply named among positive indicators of project sustainability in two other cases.
In our sample, external contributors typically produced less than 10\% of project commits.
From the practical standpoint, it might mean that external contributors are more important as a recruitment pool to draw new core members, rather than a substantial source of effort supply.

On the opposite side, the maintainer of P2 deliberately rejected all external code contributions to assert full control over the code.
The original intention was to eventually monetize the project, but among other reasons the maintainer indicated it was also to save time on code reviews.
At the moment, the project was characterized by the maintainer as not sustainable.

\textbf{Project state}, \ie the place of project in its lifecycle, was named as a sustainability factor in several projects.
Feature complete projects, \ie those already implemented all planned features (P3, P8, P14), do not deal with the same amount of workload as projects under active development.
Feature completeness is a known phenomenon, being one of the common reasons for projects to stop their development~\cite{coelho2017modern}.
Maintainers in these projects reported dealing with manageable amount of requests, most of which were due to edge use cases or external factors - \quot{The rate of actual bugs has been steadily decreasing so maintenance costs are not too high; our greatest maintenance cost comes from changes in upstream packages}.
A similar statement
 was made by a maintainer of a project with relatively small code base (P5).

On the opposite side of the spectrum, we have a project under active development (P12).
This project has large user base, and 
has to be compatible with multiple platforms and dependency versions, including outdated ones.
With extra overhead to maintain compatibility and substantial technical debt, this project is characterized as challenged by its maintainer.

What seems particularly interesting about P12 is that, besides being under active development, it might never become feature complete.
This project is constantly expanded to support new scenarios, and essentially has unlimited scope.
This situation is by far not unique, even in this study we observed several projects that can be extended indefinitely.
For example, P18, an academic project, is constantly adapting to new directions of research and cannot possibly be completed.
Similarly, P7 also can be extended with new features almost indefinitely.

\textbf{User support practices}, in particular maintainers' willingness to answer support questions, rather than offloading them to community, was mentioned as a sustainability factors by several maintainers.
In many projects, a substantial portion, and often the majority, of effort demand comes from questions and issues in users' code (P1, P3, P5, P6, P8, P9, P10, P13, P14).
Maintainers reported using different practices to cope with these issues, including
encouraging community member to respond to these issues (P1),
treating them as lower priority items (P3, P5, P6) -- \quot{going through our questions has become a kind of procrastination and something I like to do when sitting in a train or similar},
utilizing issue templates (P1), 
or, when resources allow, simply answer them (P3, P8, P10, P13, P14).

Multiple maintainers complained about high number of low quality issue reports among this class of issues, \eg
\quot{Among opened issues about half of them I would call garbage, they have absolutely irrelevant questions and it is possible to find the answer either by doing GH issue search or by googling for a couple of minutes} (P9).  
It was also reported that such issues, even seemingly unattended, draw project resources:
\quot{Around a quarter of all issues are considered invalid... These issues do not get further attention, but the effort needed to fairly identify these issues as such is a significant portion of the time I spend} (P5).  


\vspace{1em}
\subsubsection{Effort demand management strategies}~

\textbf{User impact} is, perhaps, the most common important factor used by maintainers to prioritize effort demand (P2, P3, P5, P10, P11, P12, P14).
Even when not stated explicitly, high impact requests are often prioritized by other means, 
\eg by putting bugs over other types of reported issues.
User impact is articulated in multiple ways, \eg by giving higher priority to requests that don't have a workaround (P2, P3), affect more users (P2, P3, P11, P12), or impose a security threat (P12).  
Prioritization of high impact requests seems to be a common approach, 
not induced by any specific project context factors.

\textbf{Cost}, \ie effort required to fix a bug or implement a feature, 
is often considered in requests prioritization (P2, P3, P5, P10, P12).
For example, requests coming with a pull request and thus having lower cost to implement, are more likely to be satisfied (P5); in other cases, maintainers use their own estimate of what it will take to implement the requested feature or fix a bug.

\textbf{Own interests} of the maintainer were named the most important criteria for request prioritization by maintainers of P1 and P13 --- \quot{Whatever strikes my fancy} (P13).
Similarly, in two out of three projects controlled by companies in our sample (P4 and P9), 
internal issues had the highest priority.
In other projects maintained by community and volunteers were factored into request prioritization, even though not being the decisive criteria (P2, P5, P8, P11).

\textbf{Issue type} was used by for effort prioritization at some degree by nearly all projects.
Examples include giving higher priority to bugs over other request types (P1, P5, P6, P8, P9, P10), 
or giving lower priority to questions (P5, P6, P10).
The ranking order, bugs over feature requests over questions, was consistent across all projects.

The most noticeable difference in prioritization strategies was observed in treating questions.
Some projects making sure to answer all questions (P3, P10, P14) ---
\quot{I make a point to be sure that every question gets an answer, though sometimes it might take me a few weeks} (P3),
while others can be less committed to do so (P5, P7) -- 
\quot{As a maintainer, unfortunately, there is little incentive to answer a too trivial question, since with asking such a question, the author demonstrates little technical understanding and as such is considered unlikely to ever contribute to the project}.  

\textbf{Quality of request} was reported to be used in prioritization in several projects (P5, P7, P12).
Besides naturally being unable to address invalid or incomprehensible requests, 
at least occasionally some requests are ignored because of their quality -- 
\quot{it's worth mentioning that some issues are addressed by explicitly choosing a path of no action} (P7).  

\subsection{\rr{sources} sources of effort demand}

In our sample, over half of all issues  (33 out of 64) originated from commercial, usually work-related, context.
By the reporters usage status, almost every other issue (30 out of 64) was reported by an established user of the software, as opposed to adopters or ad-hoc users.
We did not find any significant relation between issue origin context and their reporter's usage status except a small class of non-users coming from OSS context.
The statistics of issues origin contexts and reporters' usage status can be found in Table \ref{tab:issue_sources}.

\begin{table*}[h]
  \caption{Issue origin context by reporter's usage status}
  \label{tab:issue_sources}
  \begin{tabular}{p{3.0cm}C{1.9cm}C{1.3cm}C{1.9cm}C{1.3cm}C{1.3cm}C{1cm}}
    \toprule
    
    & \multicolumn{5}{c}{Issue origin context}
    \\
    \cmidrule(lr){2-6}
    Reporter's usage status
    & OSS-related
    & academic
    & commercial
    & personal
    & other
    & total
    \\
    \midrule
    non-user            & 4 & 0 & 0  & 0   & 0 & 4  \\  
    one-time user       & 0 & 2 & 2  & 3   & 1 & 8  \\  
    adopter             & 0 & 1 & 13 & 4   & 1 & 19  \\  
    established user    & 1 & 3 & 17 & 8   & 1 & 30  \\  
    did not disclose    & 0 & 0 & 1  & 2   & 0 & 3  \\  
    \midrule
    Issue type \\
    \midrule
    bug                   & 5 & 2 & 7 & 5     & 0 & 19 \\
    feature request       & 0 & 0 & 7 & 3     & 1 & 11 \\
    error in user code    & 0 & 2 & 4 & 5     & 0 & 10 \\
    question              & 0 & 1 & 7 & 2     & 1 & 11 \\
    other                 & 0 & 1 & 8 & 3     & 1 & 13 \\
    \midrule
    total               & 5 & 6 & 33 & 17   & 3 & 64 \\
  \bottomrule
\end{tabular}
\end{table*}

We found that reporter's usage status is correlated with the issue type (as, \eg bug, feature request or question).
New adopters and one-time users (more about usage statuses in Section \ref{sect:sources_usage}) were more likely to ask questions,
while established users and a special class of non-users were more likely to report bugs.
The statistics of reporters usage status relation to issue types can be found in Table \ref{tab:issue_type_by_status}.

\begin{table*}[h]
  \caption{Issue types by reporter's usage status}
  \label{tab:issue_type_by_status}
  \center
  
  \begin{tabular}{p{2.5cm}C{1.3cm}C{1.3cm}C{1.3cm}C{1.9cm}C{1.3cm}C{1cm}}
    \toprule
    
    & \multicolumn{5}{c}{Reporter's usage status}
    \\
    \cmidrule(lr){2-6}
    Issue type
    & non-user
    & one-time user
    & adopter
    & established user
    & did not disclose
    & total
    \\
    \midrule
    bug                   & 4 & 1 & 2 & 12    & 0 & 19 \\
    feature request       & 0 & 2 & 4 & 5     & 0 & 11 \\
    error in user code    & 0 & 1 & 2 & 6     & 1 & 13 \\
    question              & 0 & 3 & 6 & 1     & 1 & 11 \\
    other                 & 0 & 1 & 5 & 6     & 1 & 13 \\
  \bottomrule
\end{tabular}
\end{table*}

\vspace{1em}
\subsubsection{Sources of issues by context}~
\label{sect:sources_context}

\textbf{Commercial.}
Over a half of respondents, 33 out of 64, reported their issues 
as originating from work-related environment
or personal projects that were intended for potential commercialization.
One of the interviewed maintainers expressed confidence that his project is actively used by corporations, while others did not emphasize this aspect.
Since none of the observed issues could be clearly identified as commercial from its content,
the degree of maintainers' awareness of commercial involvement in their projects is unclear.

The structure of ``commercial'' effort demand in our sample seems to be quite different from other issues.
Most environment-related issues, such as compatibility issues with OS, hardware configuration, or dependency versions, originated from commercial context.
This is somewhat intuitive, since commercial players do have access to more diverse infrastructure than individuals.
A potential implication is that if, compared to individuals, 
commercial players use legacy software for longer,
their share of effort demand is expected to increase the older the project gets.

Another observation common for commercial projects is that issues originate farther from issue reporters.
While individuals might experience issues first hand, corporate software developers discover issues on the customer side, remote servers, in a dependency of a dependency, a legacy project etc.
Often, this ``distance'' from the issue source affects the extent of control
the reporter has over the issue, limiting their ability to deploy a workaround
(\eg a dependency version cannot be changed as it has negative effects on the system).
The implications of this observation is that issues originating from commercial context more often come from niche use cases, often considered as low impact by maintainers, 
and are less likely to have workarounds (which usually means higher priority).
These cases might be exploited by challenged projects as a perfect point to negotiate with effort consumers.

In four cases out of seven ``commercial'' issues related to package adoption,
such as installation issues and starter support questions,
issues were reported by people in entry level positions (three interns and one fresh engineer),
working on exploratory projects.
While the observed sample of such issues is small, a potential implication is that adoption-related issues, even coming from commercial users, might not be the best point for resource negotiation for project maintainers.

\textbf{Personal or hobby-related.} The second biggest source of issues, 17 out of 64, were personal projects.
All these respondents discovered issues in end-programmer projects, interacting with these projects directly, as opposed to a dependency of a dependency, or merely using the software without any programming involved.

Most respondents in this category seem to be experienced programmers engaged in software development for fun, \eg running a web page for a local fire brigade or a personal website, adding functions to a smart home system, etc.
Few respondents also reported discovering issues while proactively learning new skills to advance their professional careers: ``It was only for self-guided growth honestly.Which could be a advantage for me in the future when I apply to jobs''.
While in neither of these scenarios such users have high stakes in the project or can contribute substantial resources, 
they might play the role of early adopters for new software and could be instrumental for its further adoption in the industry.

\textbf{Academic.} 
In our sample, six out of 61 issues originated from academic context.
%
These issues can be further split into two categories, three coming from research-related projects and three originating from class environment.
All issues originating from class environment were usage or installation questions, and none of these reporters continued using the library after finishing their class project.
Issues originating from research environment were all non-trivial bug reports reported by long-term users.
In some sense, research-related issues were similar to ``commercial'' ones, being triggered by platform changes and more complex usage scenarios.

\textbf{OSS-related.} A distinct small class of issues was reported by maintainers OSS projects. 
While it is relatively rare in our sample (five out of 64), 
reporters of these issues tend to report hundreds, sometimes thousands, 
of issues per year in many different projects.
One of these issues was reported by a developer from a dependent feature-rich software project, and four others were reported by maintainers of three different Linux distributions.
In all of these cases, the reported issues were discovered by automatic tests and were caused by compatibility with other dependencies or platform updates.

Reporters of such issues might be of a special interest to project maintainers.
While they might be less likely to contribute code or other resources,
issues reported by them have very high multiplicative impact, 
as they effectively serve as proxies for a much bigger user base.
Also, they proactively test software with updates that are not yet widely deployed:
\quot{We often upgrade system dependencies much earlier than project developers do, as part of "unstable" or "staging" repositories...
New versions of dependencies often  require some changes to the project source code, for example adapting to renamed functions. When we discover these, we submit issues to add this  compatibility}.
At the same time, the mere presence of a package in repositories of a Linux distribution might both indicate package recognition and create additional effort demand due to bigger user base.

\vspace{1em}
\subsubsection{Sources of issues by usage}~
\label{sect:sources_usage}

We found that usage status is represented by a spectrum of possible stages of adoption, 
rather than being a binary classification into users and new adopters.
Common notion of library adoption assumes conscious choice, direct usage,
and intention to use the library in the future.
Contrary, we observed people using software without even realizing it,
\eg through a dependency or supporting infrastructure.
People are involuntary assigned to projects, 
and sometimes work on one-time tasks far from their main field, 
limiting potential future reuse.
In this study, we build our analysis around four main usage statuses, namely:
established users, new adopters, one-time users, and non-users.

\textbf{Non-users.}
As previously mentioned, four respondents in our sample represented a special case of users, Linux distributions' maintainers. 
These users report bugs discovered by automatic tests, 
without ever using this software or planning to do so 
(more details in Section \ref{sect:sources_context}).
Effectively, this special class of \textit{non-users} serves as a proxy to a much bigger userbase.
Even though this group of users is fairly small, due to their distinct role in the software ecosystem we recognize them as a distinct separate class.


\textbf{Established users.}
Almost half of respondents (30 people) started using the software a while ago (usually, years ago), and by the time of reporting the issue were reasonably familiar with it.
Twelve of these respondents did not use the software directly and were exposed to it through a dependency in a legacy or a third party project, or were assigned to work on a project that used this software, which shows that software adoption is not always voluntary.

Established users reported bugs more often (40\% of their requests) than new adopters  and one time users (10\% and 13\%, respectively).
Intuitively, established users are more familiar with the software and thus they are less likely to ask questions.
They are, however, more likely to engage in advanced use cases, which might be less documented, and run into less obvious problems in their code or discover bugs in less used parts of the project.
Also, as more active users of the software, established users are more likely to be first to discover newly introduced bugs.

\textbf{Adopters.} Nineteen respondents reported their issues either shortly after starting to use the software, or while being in the process of learning it for future adoption.
Besides users representing a ``normal'' adoption cycle, \ie seeking for projects providing desired functionality, attempting to use them and possibly starting to use it long-term,
two respondents indicated that they were aware of the available solution long time ago and discovered issues the first time they actually tried to use it.
While these users are no different from regular adopters from the resource standpoint, it indicates existence of ``latent users'', who are already determined to adopt the software but did not have a chance to do it yet.

Among adopters, we also observed some variation of commitment to continue using the library, with an extreme case of one-time users.
We observed several ``just-in-case'' adopters, who are learning how to use the software as self-guided learning, without a specific application in mind.
For example, one of these users was primarily working with Python web frameworks and wanted to learn more about asynchronous alternatives in to strengthen their professional profile, rather than to fulfill an immediate need in an existing project.

New adopters in our sample asked more questions, comparing to established users.
This difference is intuitively explained with their lack of familiarity with project features and documentation.
In our sample, we observed somewhat higher number of feature requests coming from new adopters.
In all four cases, these were experienced developers evaluating projects to fit their environments, asking maintainers to implement missing features to match their needs.

\textbf{One time users.} Finally, a group of eight reporters discovered their issues while working with the software on a one-time basis, without long term plans to adopt it.
Three of these reporters came from academic environment, where usage of these particular software was required in the class project.
Four remaining users were reasonably experienced programmers, working on side projects not aligned with their primary domain.
One of them was working on a proof-of-concept project, and was looking for a standalone implementation of a function that was present in a bigger framework they were normally using.
In this situation, the library implementing this function was a temporary replacement, not a long-term solution the user or the company would normally use.

One time users are similar to new adopters in their degree of familiarity with the project, just not intending to continue using the software.
Just as among new adopters, the dominant type of requests filed by one time users, were questions.


\subsection{RQ3, Signals to differentiate issues by source}

\begin{table}
  \small
  \caption{Signals to differentiate between issue sources}
  \label{tab:signals}
  \begin{tabular}{p{3.5cm}p{3cm}p{1cm}cccc}
    \toprule
    Signal
    & Issue source
    & Count
    & Average
    & $\sigma$
    & Cohen's D
    & $p$
    \\
    \midrule
    Job profile match
    & commercial & 25 & 0.60 & 0.50 & 0.50 & 0.05 \\
    &  others    & 12 & 0.25 & 0.45 \\
    \midrule
    Reported on weekend
    & personal or OSS & 22 & 0.18 & 0.39 & 0.26 & 0.08 \\
    & others          & 42 & 0.05 & 0.22 \\
    \midrule
    Share of weekday activity
    & commercial      & 33 & 0.85 & 0.24 & 0.02 & 0.86 \\
    & others          & 31 & 0.84 & 0.16 \\
    \midrule
    Share of private activity
    & commercial      & 33 & 0.15 & 0.32 & 0.24 & 0.07 \\
    & others          & 31 & 0.04 & 0.12 \\
    \midrule
    Share of commit activity
    & commercial      & 33 & 0.41 & 0.39 & 0.31 & 0.04 \\
    & others          & 31 & 0.60 & 0.31 \\
    \midrule
    Public adoption
    & established users        & 27 & 0.47 & 0.51 & 0.42 & 0.02 \\
    & new and one time users   & 30 & 0.19 & 0.40 \\
  \bottomrule
\end{tabular}
\end{table}


Users reporting issues discovered commercial context are more likely to have job profile that can plausibly involve using the software the issues is reported to, comparing to all other users.
The size of the difference between these groups is indicative of medium power of this signal\cite{cohen1992power},
and the difference is statistically significant at $\alpha=5\%$ level.
This signal is somewhat sparse, as we were able to identify LinkedIn handles for only 34 out of 64 respondents, or 58\%. 
With relatively high cost of mining LinkedIn handles and sparsity issues,
this signal alone, despite the highest discriminative power, has only limited practical application.

Issues originating from personal projects and OSS context are more often reported on weekends comparing to all other issues (18\% vs.\ 5\%).
However, this difference is not sufficiently high to identify issue sources in practice.
Another observation here is even personal project and OSS issues are more likely to be reported on weekdays comparing to random chance (82\% vs.\ 71\%).

Reporters of ``commercial'' issues tend to have almost exactly the same share of weekday activity and only slightly higher share of private activity in their \GH profiles, comparing to all other users.
This goes in line with the previous observation that issues originating from personal and OSS projects also tend to be reported on weekdays.

Reporters of ``commercial'' issues on average tend to have slightly higher share of private contributions.
Further check revealed that only eight issue reporters in our sample had more than 10\% of private contributions in the last yea. 
Six of them (75\%) reported ``commercial'' issues, comparing to a random chance of 54\% (see Section \ref{sect:sources_context}).
So, the issue is not that this signal lacks discriminative power, but that it is too sparse.


Reporters of ``commercial'' issues have lower share of commit contributions on average, comparing to reporters of other issues.
However, there are both ``non-commercial'' appropriators with mostly issues activity, like Linux distribution maintainers described in Section \ref{sect:sources_context}, and ``commercial'' users having a lot of public code activity.
Overall, the discriminative power of this signal is small.


We found that less than a half of established users used their software publicly.
At the same time, almost every fifth adopter or a one-time user publicly used the software they reported issues to.
From the interview responses, we learned following explanations for non-public usage:
\begin{itemize}
    \item issue originated in proprietary code, often in a work-related context.
    \item many personal projects are not shared publicly, either being stored in private repositories or not being uploaded to code hosting platforms at all.
    \item end-user software, such as command line utilities and desktop programs, is not imported the same way as libraries. Usage of such software is practically untraceable.
    \item the issue was triggered by an indirect dependency, \eg dependency of a dependency
\end{itemize}
Public usage by in adopters and one-time user repositories (5 cases in our sample) came from adoption attempts and one-time projects that were shared on \GH.
Overall, public usage has medium predictive power to differentiate between established users from adopters and one-time users, with Cohen's D of 0.42.


\section{Discussion and implications}

In this study, we conducted a series of interviews with maintainers of projects facing high effort demand, interviewed 64 issue reporters about sources of their issues, and evaluated a set of observable signals for their ability to differentiate reported issues by sources.

\subsection{\rr{factors}, effort management practices and their relation to project context}

In this study, we observed that maintainers in multiple projects with high effort demand use similar prioritization strategies and have consistent interpretation of sustainability factors in their projects.
We also observed prevalence of questions in effort demand structure of these projects, which was also consistent across projects.
The most interesting finding, however, come out from comparison of projects facing high effort demand to randomly sampled popular projects.
It seems that vast majority of projects with high effort demand combine popularity with a specific role in the dependency chain.

Many sustainability factors named by maintainers and effort demand prioritization strategies were common across sampled projects.
For example, requests with higher user impact were almost unconditionally given higher priority, and, among other issues, bugs were prioritized over feature requests, with questions typically being the lowest priority.
On the effort demand side, the pattern also seems to be common across projects.
Questions seem to be the most prolific type of requests, making a substantial article of effort demand in many projects in our sample, sometimes the majority of them (P1, P6).
As the lowest priority items, questions were the first type of effort demand to be cut off if the project was low on resources.

Maintainers' decision whether to address all requests or skip low priority ones seems to be dictated by a simple equation of whether they have enough effort supply to match the demand.
Projects capable of addressing all requests are often feature complete (P3, P14), implement a rather small scope (P10, P14), or have fewer users, \ie have relatively lower effort demand.
In addition, some of them have bigger core team (P3, P10), have active external contributors, or supported by a company (P3), \ie also have more effort supply.
On the opposite side, projects skipping some of the requests have fewer or no reinforcing factors, but have more users.
Potentially, it could mean that adjusting project practices to reduce cost of questions,
\eg by offloading them to community as it was done in \pkg{numpy} and \pkg{scipy},
might be a cost-effective sustainability improvement measure in challenged projects.


The question central to this study, however, is where does this effort demand comes from.
Looking at the projects with high number of reported issues - this is how projects were sampled for this part of the study - we can see these high numbers are in a large part created by an influx of questions. 
What makes these project so special and creates so many questions, is a combination of their place in the dependency chain and high popularity.
Vast majority of these projects is either end user software, \ie intended to be directly run by users, or end programmer libraries, \ie used by programmers in projects that are not intended for reuse, such as web sites, ML projects etc.

One explanation for higher share of questions in end user and end programmer projects is their audience.
Intuitively, projects higher up in the dependency chain implement smaller lower level ``building bricks'' to be reused by other programmers.
Projects farther down the dependency chain tend to implement higher abstraction levels and have bigger scope.
At the very end of the chain, we have end user software, which directly performs its functions, 
rather than being reused in other programs.
The farther down the chain we go, the less programming experience typically is required, with end user software often being used by non-programmers.
End programmer software, \ie libraries intended to be used in projects catering to end users, is often among the first things new programmers learn, \eg a web framework like \pkg{django} or a data manipulation library like \pkg{pandas}.
This does not mean there are no experts in end user software or end programmer projects,
but these projects are more likely to be used by inexperienced developers, 
which have questions more often.

By the same reason, end user and end programmer software is likely to have more users.
Software farther down the dependency chain implements higher level abstractions, and thus might have lower the entry barriers for programmers and end users.
At the same time, it often delivers more end user value than low level primitives implemented by libraries at the top of the dependency chain.
So, not every end user or end programmer software has a lot of users, but they might have bigger target audience and thus are more likely to have big user base than low-level libraries.

\subsection{\rr{sources}, sources of effort demand}

In this study, we observed strong relation between reporter's usage status and the type of issues they reported,
with established users reporting dominantly bugs, 
and one-time users and adopters asking more questions.
We did not observe significant correlation between issue origin context (as, \eg commercial environment or personal project) and reporters' usage status.
We also did not find a noticeable relation between issue origin and the request type (as, \eg bug, feature request or question).

While in our sample most issues originated from commercial context and were dominantly discovered by established users of the software,
this might not be descriptive of the general effort demand distribution.
As we noted before, \GH users with empty profiles generate a substantial portion of effort demand.
At the same time, the response rate among these users was very low, making them sort of a ``dark matter'', a massive, yet unobservable, portion of the \GH population.

Most of support questions and ``beginner issues'', like installation related problems, are reported by people with empty profiles.
At the same time, many ``advanced'' issues like non-trivial bug reports and requests for advanced features are reported by people with decorated profiles.
A potential explanation can be users' tenure, so that experienced programmers are less likely to look for support and also tend to have stronger profiles to appeal to recruiters, while inexperienced programmers and new \GH users are less likely to build appealing public image, while more likely to ask questions.
This phenomenon was not the major point of this study, so at this point we can only report it and accept that our sample is potentially biased towards more experienced programmers.



\subsection{\rr{signals}, signals to differentiate effort demand}

After evaluating a set of signals, we did not find a single one that could decisively differentiate effort demand requests by their origin context or reporter's usage status, 
but we found there is a set of medium strength signals that can be used jointly.
One of the inherent challenges in differentiating issue sources is the large amount of users with empty profiles.
For these users, we can only use signals coming from the issue report itself, but cannot derive reporter's affiliation, position and usage status, which might be critical for resources negotiation.

Another challenge to issue differentiation is interpretation of the signals.
Many signals are non-linear in nature, making them less fit for traditional classification models like logistic regression.
However, many more reporters, regardless of their background, have small share of private activity here and there, thus making means of these distributions very close.
In this situation, humans will easily identify the few ``commercial'' reporters, while linear models will likely put the decision boundary somewhere between the two means, rather than discarding low confidence predictions.
With this example in mind, signals to differentiate between issue sources should not be merely extracted, but engineered, taking such interpretation into account.

\subsection{Implications}

Questions, as we observed, make a substantial portion of effort demand in some projects.
They are especially common in projects closer to the end of the dependency chain, serving to end users or end programmers,
sometimes potentially enough to challenge those projects' sustainability.
Popular end programmer projects, such as \pkg{numpy} and \pkg{scipy} offloaded them to community by moving questions to \SO, 
which seems to be an effective measure to conserve maintainers' effort.

However, moving support to \SO is not an option for end user projects,
as it handles exclusively programming-related questions.
While it might not be a problem for StackExchange, the network \SO belongs to, to create another site dedicated to end user support, a broader problem is that there might not be an established expert end user community to use as an effort supply there.
Vocalizing the need for such platform and creation of such community is perhaps the first step to improve sustainability of such projects.


In the second part of the study, we explored issue sources in terms of their origin context and reporter's usage status.
We discovered that established users dominantly report bugs (as opposed to questions and other types of issues), which are typically given the highest priority among other issue types by maintainers.
This finding challenges our initial assumption that for the purpose of resource negotiation maintainers will have better leverage over established users, as more dependent on their projects.

We also found that commercial users more often experience issues by running software in uncommon environments, \eg a combination of a specific OS and dependency versions.
Maintainers reported to give less priority to such niche cases as they only affect a handful of users.
The implication of these observations is that perhaps the ideal point for resource negotiation might be niche bugs and feature requests, rather than any requests reported by established users representing large organizations.


In the third part, we found that there are no signals that can decisively differentiate issues by their sources, but there is a set of medium strength signals that can be used jointly.
However, there are some inherent challenges to using these signals.
First, they aren't free to obtain, \eg counting the amount of private contributions in a \GH user's profile is not trivial.
Second, these signals aren't always available -- there are a lot of users with empty profiles and absolutely no activity except this reported issue.
Finally, these signals need interpretation -- we need to use a tool, or at least a bit of human judgement, to come to a conclusion about the source of the issue.

A much easier way, however, would be to simply ask issue reporters.
In fact, in one of the studied projects an issue template included a question about reporter's experience with the library.
With enough projects doing this, it might be a perfect opportunity to mine user status at scale to evaluate more signals.
There are still issues with self-reporting, \eg users might not be willing to disclose their commercial affiliation if they know maintainers might request some resources in exchange for addressing their request.
Doing the reverse, however, \ie creating an ``express lane'' for requests from sponsoring organizations, might actually encourage users to self-report.


Finally, a rather philosophical question raised by this study is, whether Open Source Software can be interpreted as a \textit{public good}? 
There is definitely a lot of similarity -- just as a public good,
OSS is non-excludable, and non-rivalrous, \ie anyone can access and one person using it does not prevent others from using, somewhat like public roads.
However, as we observed in this study, while the software itself can be copied almost indefinitely, 
the maintainers effort is fundamentally
\textit{subtractive}~\cite{ostrom2010beyond}, 
\ie resource units used by one party are not available to others.

As open-source practitioners have started to argue,%
\footnote{See blog posts by C.\ Titus Brown 
\url{http://ivory.idyll.org/blog/2018-oss-framework-cpr.html} 
and Nadia Eghbal \url{https://nadiaeghbal.com/tragedy-of-the-commons}}
maintenance effort for open-source infrastructure should be more 
naturally thought of as a \textit{common pool resource} (CPR)%
~\cite{ostrom1990governing} than a public good, in that the effort 
spent by maintainers addressing any particular request, fixing bugs, 
writing documentation, or adding new features is rivalrous.
A classical example of a CPR is a shared grazing area%
~\cite{prediger2011impact} --- it is rivalrous in the sense that 
overuse by one consumer reduces the ability 
of others to consume the resource; if the pasture is subject to 
excessive grazing, it may erode and yield less benefit to its users.
In our case, since the supply of maintenance effort is inherently 
limited (\eg by the number of qualified contributors and the number of hours 
in a day), effort consumed by one consumer (\eg addressing a particular 
request generated by some user) may similarly reduce the ability of 
open-source contributors to address other maintenance tasks. 

The CPR nature of maintenance effort in open-source increases the
likelihood that selfish but rational ``tragedy of the commons''%
~\cite{hardin1968tragedy} behavior would occur, where all with access 
to a jointly held resource would over-appropriate and under-provision 
(\ie insufficiently contribute back), eventually destroying the resource.
As shown in Figure~\ref{fig:freeriders}, there are signs of such 
behavior occurring --- most appropriators of maintenance effort 
(\ie issue reporters) in the open-source Python PyPI projects do not 
participate in the provision of the resource by making project 
contributions (\ie commits).
In our case, similarly to excessive grazing, it can be expected that 
over-consumption of maintenance effort may negatively affect the 
sustainability of individual projects (\eg through maintainer burnout) 
and, by extension, of the open-source ecosystem as a whole.

Yet when viewed through the Elinor Ostrom’s 
theoretical framework of CPR~\cite{ostrom1990governing}, a substantial body of research points 
the way toward understanding on how to achieve sustainability.
Ostrom undertook a review of field studies and found communities that 
had in some cases sustained CPRs for years, decades, or even generations. 
From this analysis, she induced eight design principles that characterized communities that successfully managed CPRs~\cite{ostrom1990governing}.
Among these eight, three seem most directly and immediately related 
to sustaining open-source maintenance effort: 
(1)~\textit{boundaries}, \ie distinction between those who are regarded 
as having the right to appropriate maintenance effort, \eg whose pull 
requests and issues should be attended to quickly, and those whose 
attempts to appropriate effort are considered less legitimate;
(2)~\textit{congruence between provision and appropriation}, \ie rules 
and norms about what entities are expected or required to contribute 
effort must match the effort needed by the project under the existing 
conditions of use and change;
and (3)~\textit{monitoring}, \ie actively audit the CPR conditions 
and behavior of appropriators.

\section{Conclusions}

We conducted a study of issue sources in OSS projects, using a combination of survey and data mining.
We evaluated signals that can be used to differentiate between types of appropriators and their project adoption status.
We also surveyed OSS project maintainers about current ways of effort demand prioritization.

Perhaps, the biggest finding of this study is that popular projects taking a specific role in the dependency chain, namely end user and end programmer software, are specifically prone to be overwhelmed with effort demand, especially in form of questions.
While end programmer projects can offload questions to community on other platforms, such as \SO, there is no equivalent support platform for end user projects

Another finding of this study is that established users dominantly report bugs, while new adopters and one time users mostly ask questions.
This might allow to infer reporter's usage status, which is usually not visible, from the type of issue they report.

We observed a special type of \textit{non-users}, which report bugs discovered by autotests.
In our sample, four of five such users were Linux distribution maintainers, serving as an effective proxy for a much larger user base.

Finally, we theorized about possible ways current effort management practices can be improved to increase sustainability of OSS projects.
The main idea in this part is that, perhaps, Open Source software should not be treated as a public good, but rather as a Common Pool Resource due to the subtractive nature of maintenance effort.



\section{Threats to validity}

Just as any other qualitative study on a limited sample,
this work has very limited statistical power in representing effort demand distribution.
It is conceived as a case study to generate hypotheses, and will require quantitative analysis 
on a much larger scale to confirm them.
Two particular challenges of this study are possible self-selection bias 
and possible differences in practices of the studied software ecosystem.

We observed that \GH users with empty profiles generate a substantial portion of effort demand.
The response rate among these users was was three times lower comparing to other users, which might indicate we are dealing with self-selection bias.
In this case, interview responses will not be representative of the general population.
We tried to avoid interpreting descriptive demographics and limited our analysis only to interaction between different factors, which is less susceptible to such bias.
With development of more robust signals to differentiate issue sources, we might be able to overcome this limitation in the future.

This study was performed on PyPI projects, and might generalize to other ecosystems.
While no factors inherent to PyPI only were reported, 
it is plausible that practices in other ecosystems might differ to the point to challenge the conclusions of this study.
To generalize beyond Python, this study needs to be reproduced on other ecosystems.

For now, we note these issues as potential threats to validity and leave them for future work.

\balance
\bibliographystyle{SIGCHI-Reference-Format}
\bibliography{issues}


\end{document}